\documentclass[9pt,twocolumn,twoside]{opticajnl}
\journal{opticajournal} 
\usepackage{bibunits}

\setboolean{shortarticle}{false}

\usepackage{lineno}

\title{Symmetry-Protected Dissipative Kerr Solitons in Doubly Resonant Cavities via Third-Harmonic Coupling}

\author[1,2]{ Zhibin Ren}
\author[1,2]{ Jun Ji}
\author[1,2]{ Benli Yu}
\author[1,2,*]{ Zhiqiang Wang}

\affil[1]{State Key Laboratory of Opto-Electronic Information Acquisition and Protection Technology $\&$ School of Optoelectronic Science and Engineering, Anhui University, Hefei, 230601, Anhui, P. R. China}
\affil[2]{Information Materials and Intelligent Sensing Laboratory of Anhui Province, Anhui University, Hefei 230039, China}

\affil[*]{zhiqiangwang@ahu.edu.cn}

\begin{abstract}
Bright dissipative Kerr solitons (DKSs) in microresonators have conventionally been confined to the anomalous-dispersion, red-detuned regime. Here, we show that coherent third-harmonic generation (THG) in a doubly resonant $\chi^{(3)}$ microcavity fundamentally overcomes this constraint. By adiabatically reducing the coupled dynamics in the cascaded regime, we find that harmonic back-action manifests as an even-parity nonlinear loss paired with an odd-parity effective quintic nonlinearity with respect to the third-harmonic detuning. This parity structure endows the system with exact invariance under the simultaneous sign inversion of chromatic dispersion and cavity detunings. Supported by linear modulation instability analysis, variational double-balance theory, and full coupled simulations, we demonstrate that mutually conjugate dual-color bright solitons characterized by a $\text{sech}^{1/2}$ field profile and a $2.6339 \tau_0$ full-width-at-half-maximum scaling law are sustained across opposite dispersion and detuning landscapes, including the conventionally forbidden normal-dispersion and blue-detuned regime. Furthermore, these localized states remain robust against intrinsic Kerr perturbations, group-velocity walk-off, and detuning mismatch, and can be excited from noise via reversed frequency scanning. Our findings establish cascaded THG engineering as a versatile route toward broadband short-wavelength microcombs in wide-bandgap platforms.
\end{abstract}

\setboolean{displaycopyright}{false} 

\begin{document}
\maketitle

\begin{bibunit}[unsrt]

\section{Introduction}
Dissipative Kerr solitons (DKSs) in coherently driven microresonators have revolutionized broadband optical frequency comb generation, underpinning advances in precision metrology, spectroscopy, and optical communications \cite{udem2002optical, kippenberg2011microresonator, pasquazi2018micro}. Governed by the canonical Lugiato--Lefever equation (LLE), DKS formation requires a double balance wherein Kerr nonlinearity compensates for chromatic dispersion while external driving offsets cavity dissipation \cite{lugiato2018lugiato}. Within this single-field paradigm, stable bright DKSs are strictly confined to the anomalous group-velocity dispersion (GVD) and red-detuned regime \cite{akhmediev2008dissipative, godey2014stability}. Although dispersion-managed solitons \cite{dong2020stretched, spiess2021chirped}, dark pulses \cite{xue2015mode}, and platicons \cite{lihachev2022platicon} extend comb operation into zero- or normal-GVD regimes, they remain tethered to red detuning because the blue-detuned regime lacks the continuous-wave (CW) bistability required to sustain localized states. Overcoming both dispersion and detuning barriers simultaneously therefore demands a fundamental restructuring of the cavity nonlinear phase balance.

Introducing inter-band harmonic coupling beyond the single-field Kerr framework offers a powerful route to reshape dissipative self-organization \cite{englebert2026temporal, leo2016walk, mosca2018modulation, szabados2020frequency}. While cascaded $\chi^{(2)}$ solitons \cite{wu2025ultraflat, nie2020quadratic, musgrave2026dissipative, nie2025dissipative} and $\chi^{(2)}$--$\chi^{(3)}$ simultons \cite{ding2024theoretical} exploit multi-harmonic feedback to tailor soliton dynamics, $\chi^{(2)}$ platforms are restricted to non-centrosymmetric materials and face stringent dual-resonance phase-matching constraints. By contrast, third-harmonic generation (THG) arises naturally from the ubiquitous $\chi^{(3)}$ susceptibility \cite{saltiel1997high, saltiel1998nonlinear, bache2012higher}, with photo-induced and intermodal phase-matched THG recently demonstrated in high-$Q$ silicon nitride and silica microresonators \cite{hu2022photo, soares2023third}. Mean-field studies further reveal that coherent TH feedback induces multistability \cite{hansson2023modeling} and numerically hints at THG-assisted platicons under normal GVD \cite{zhang2022third}.

Despite these advances, existing THG-based DKS comb studies have largely relied on numerical exploration within the conventional anomalous-dispersion, red-detuned regime \cite{hansson2023modeling} or observed only flat-top platicon states under normal dispersion \cite{zhang2022third}. Fundamentally, whether coherent harmonic back-action in a purely $\chi^{(3)}$ cavity can induce a non-perturbative polarity reversal of the effective nonlinear potential that is sufficient to overturn the rigid sign-locking between GVD and cavity detuning remains an open question. Resolving this challenge is crucial not only for uncovering hidden symmetries in driven-dissipative systems, but also for overcoming the intrinsic material-dispersion barrier that impedes bright soliton generation in the visible and ultraviolet spectral regions.

In this article, we show that coherent TH coupling in doubly resonant Kerr microcavities fundamentally overcomes these dispersion and detuning constraints. By adiabatically reducing the coupled LLEs in the cascaded regime, we demonstrate that TH back-action manifests as an even-parity nonlinear loss paired with an odd-parity effective quintic nonlinearity (EQN) with respect to the TH detuning, which endows the system with exact mathematical invariance under simultaneous sign inversion of chromatic dispersion and cavity detunings. Combining linear modulation instability (MI) analysis, variational double-balance theory for nonstandard $\mathrm{sech}^{1/2}$ pulses with a $2.6339\tau_0$ full-width-at-half-maximum scaling law, and full coupled simulations, we map the soliton existence domains across opposite dispersion and detuning landscapes, including the conventionally forbidden normal-dispersion and blue-detuned regime, and analyze the transition toward flat-top TH platicons and dispersive-wave emission. Furthermore, we systematically evaluate the robustness of these localized states against intrinsic self- and cross-phase modulation, group-velocity walk-off, and detuning mismatch, demonstrate noise-seeded excitation via reversed red-to-blue frequency scanning with synchronized dual-color soliton steps, and discuss practical implementation in wide-bandgap integrated microresonators such as silicon nitride. Together, these results establish cascaded THG engineering as a versatile route toward broadband short-wavelength microcombs in wide-bandgap platforms.

\section{Cascaded Quintic Nonlinearity and Parity-Protected Inversion Symmetry}

\begin{figure}[htb!]
	\centering
	\includegraphics[width=\linewidth]{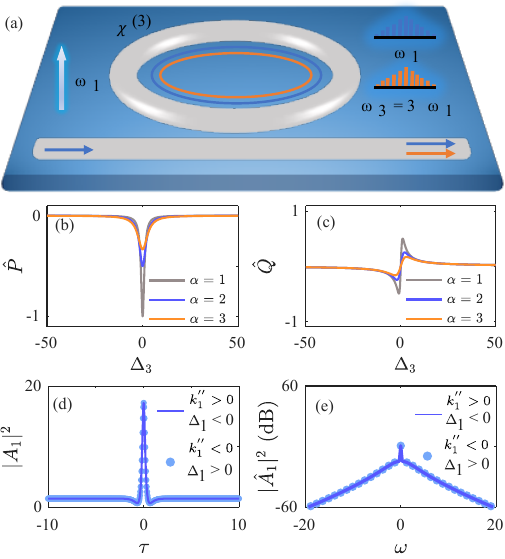}
    \caption{ Doubly resonant THG and its effective nonlinearities. (a): Schematic of a doubly resonant THG microresonator. (b) Nonlinear loss $\hat{P}$ and (c) effective quintic nonlinearity (EQN, $\hat{Q}$) as functions of the TH detuning $\Delta_3$ for different loss ratios $\alpha$. (d) Steady-state pulse intensity and (e) power spectrum for $\alpha=2$. The solid curves and scatter points represent the results obtained before and after the symmetric parameter transformation, respectively. $f=6$. ($\vert{}k''_1\vert{} = 1$). ($\vert{}\Delta_1 \vert{} =5 $).}
    \label{fig1}
\end{figure} 

Figure~\ref{fig1}(a) illustrates a doubly resonant Kerr microresonator driven by a CW pump at the fundamental frequency (FF, $\omega_1$), where third-order nonlinearity generates a coherent TH field at $\omega_3 = 3\omega_1$ \cite{hu2022photo, soares2023third, hansson2023modeling}. Incorporating coherent THG together with intrinsic self-phase modulation (SPM), cross-phase modulation (XPM), and group-velocity mismatch (GVM, $\Delta k'$), the normalized coupled Lugiato--Lefever equations (LLEs) governing the slowly varying FF and TH envelopes ($A_1, A_3$) are given in Sec.~S1 of the Supplemental Material \cite{ikeda1979multiple, boyd2008nonlinear, diels2006ultrashort, hansson2023modeling}. Throughout our numerical analysis, we adopt the sign convention $k'' > 0$ for normal group-velocity dispersion (GVD) and $k'' < 0$ for anomalous GVD, with negative and positive detunings corresponding to blue- and red-detuned operation, respectively.

When the TH field relaxes much faster than the FF field, either due to large TH detuning ($|\Delta_3| \gg 1$) or high TH decay rate ($\alpha = \kappa_3/\kappa_1 \gg 1$), adiabatic elimination ($\partial A_3/\partial t \approx 0$) at negligible walk-off and weak TH dispersion slaved $A_3$ to $A_1^3$ (see Sec.~S1). Substituting the slaved TH field back into the FF equation and expanding to fifth order in the field amplitude yields a generalized single-field LLE:

\begin{equation} \label{eq_main1}
\begin{aligned}
    \frac{\partial A_1}{\partial t} = & -(1 + i\Delta_1)A_1 - i\frac{k''_1}{2}\frac{\partial^2 A_1}{\partial \tau^2} \\
    & + i\gamma_1 |A_1|^2 A_1 + (\hat{P} + i\hat{Q})|A_1|^4 A_1 + f
    \end{aligned}
\end{equation}
where $t$ and $\tau$ are the slow- and fast-time coordinates, $f$ is the normalized pump amplitude, $\gamma_1$ is the normalized FF SPM coefficient, $\hat{P} = -\alpha/(\alpha^2 + \Delta_3^2)$ represents an effective three-photon nonlinear loss, and $\hat{Q} = \Delta_3/(\alpha^2 + \Delta_3^2)$ denotes the cascaded effective quintic nonlinearity (EQN).

To quantify when cascaded quintic feedback dominates over background cubic SPM for a localized state of peak intensity $I_0 = |A_0|^2$, we compare their respective nonlinear phase shifts and define the dimensionless control parameter (see Sec.~S1):
\begin{equation}
    \mathcal{R} \equiv \frac{\gamma_1}{|\hat{Q}|I_0} = \frac{\gamma_1(\alpha^2 + \Delta_3^2)}{|\Delta_3|I_0}
    \label{eq_R_criterion}
\end{equation}
When $\mathcal{R} \ll 1$, the cascaded fifth-order response governs the cavity nonlinear phase balance, whereas intrinsic Kerr terms act as a perturbation up to a breakdown threshold ($\mathcal{R}_{\mathrm{crit}} \approx 0.076$ in full coupled simulations with $\gamma_1:\gamma_{31}:\gamma_{13}:\gamma_3 = 1:2:2:3$; see Sec.~S1 and Fig.~S1).

Crucially, $\hat{P}$ and $\hat{Q}$ exhibit opposite parities with respect to the TH detuning $\Delta_3$. $\hat{P}$ is strictly even $[\hat{P}(-\Delta_3) = \hat{P}(\Delta_3)]$, whereas $\hat{Q}$ is strictly odd $[\hat{Q}(-\Delta_3) = -\hat{Q}(\Delta_3)]$. Varying the loss ratio $\alpha$ rescales the magnitudes of $\hat{P}$ and $\hat{Q}$ without altering their parities [Figs.~\ref{fig1}(b) and \ref{fig1}(c)]. Because the sign of $\hat{Q}$ reverses with $\Delta_3$, the system in the cascaded limit ($\mathcal{R} \to 0$) is invariant under the simultaneous parameter transformation $\mathcal{T}$:
\begin{align}
    \mathcal{T}: & (A_1, A_3) \to (A_1^*, A_3^*), \quad (\Delta_1, \Delta_3) \to (-\Delta_1, -\Delta_3), \nonumber \\
    & (k''_1, k''_3) \to (-k''_1, -k''_3)
    \label{eq_symmetry}
\end{align}
Consequently, coupled-LLE simulations (without SPM and XPM) in the $\mathcal{R} \to 0$ limit ($\alpha = 2$, $f = 6$, $\Delta k' = 0$) produce identical steady-state temporal profiles and power spectra in the normal-dispersion, blue-detuned regime ($k''_1 = 1, \Delta_1 = -5$) and the anomalous-dispersion, red-detuned regime ($k''_1 = -1, \Delta_1 = 5$) [Figs.~\ref{fig1}(d) and \ref{fig1}(e)].

This invariance also shapes the homogeneous CW steady states (see the derivation of CW solutions of $I_1$ and $I_3$ in Sec.~S2). For $f = 6$ and $\Delta_3 = 3\Delta_1$ [Fig.~\ref{fig2}(a)], the intracavity FF ($I_1$) and TH ($I_3$) intensities exhibit symmetric bistable branches across $\Delta_1 = 0$, providing CW bistability on the blue-detuned side ($\Delta_1 < 0$) that is absent in conventional single-field Kerr cavities and setting the stage for symmetric pattern and soliton formation analyzed next.

\section{Linear Instability and Double-balance conditions}

To examine whether $\mathcal{T}$ invariance governs comb formation from its onset, we perform a linear MI analysis around the homogeneous CW steady states (see Secs.~S2 and S3 of the Supplemental Material). Introducing small harmonic perturbations with wavenumber $K$ and growth rate $\lambda$ at zero group-velocity mismatch ($\Delta k' = 0$), the linear response is governed by the dispersion-modified complex detunings:
\begin{equation}
\begin{aligned}
    \mathcal{L}_1(K) &= 1 + i\left(\Delta_1 + \frac{1}{2}k''_1 K^2\right), \\
    \mathcal{L}_3(K) &= \alpha + i\left(\Delta_3 + \frac{1}{2}k''_3 K^2\right)
\end{aligned}
\label{eq_L_detuning}
\end{equation}
Under the transformation $\mathcal{T}$, the imaginary parts of $\mathcal{L}_{1,3}(K)$ invert sign while the dissipative decay rates remain unchanged, satisfying $\mathcal{L}_{1,3}'(K) = \mathcal{L}_{1,3}^*(K)$. As shown in Sec.~S3, this complex conjugation maps the $4\times 4$ Jacobian stability matrix $\mathbf{M}(K)$ via a unitary similarity transformation $\mathbf{U}\mathbf{M}^*(K)\mathbf{U}^{-1}$ with $\mathbf{U} = \mathrm{diag}(1, -1, 1, -1)$ (for $\Delta k' \neq 0$, exact invariance is recovered under the additional wavenumber reflection $K \to -K$). Because similarity transformations preserve eigenvalues up to complex conjugation ($\lambda \to \lambda^*$), the MI gain spectrum $G(K) = \max\mathrm{Re}[\lambda(K)]$ obeys:
\begin{equation}
    G(K; k''_{1,3}, \Delta_{1,3}) = G(K; -k''_{1,3}, -\Delta_{1,3}).
    \label{eq_MI_gain}
\end{equation}

\begin{figure}[htb!]
	\centering
	\includegraphics[width=\linewidth]{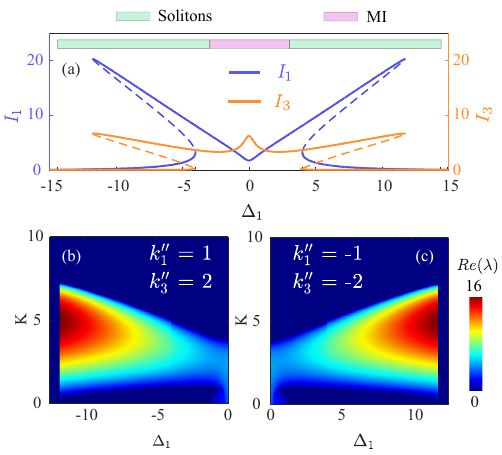}
    \caption{Bistable resonance response and MI gain maps for $k''_1 \cdot k''_3 > 0$. (a) Uniform steady-state intensities of the fundamental ($I_1$) and third-harmonic ($I_3$) fields versus detuning $\Delta_1$ at $f = 6$ and $\Delta_3 = 3\Delta_1$. Solid and dashed curves denote branches that are stable and unstable against homogeneous perturbations, respectively. (b), (c) MI gain spectra $\mathrm{Re}(\lambda)$ in the $(\Delta_1, K)$ parameter space for the normal-dispersion ($k''_1 = 1, k''_3 = 2$) and anomalous-dispersion ($k''_1 = -1, k''_3 = -2$) regimes, respectively, with $\Delta k' = 0$ and $\alpha = 1$.}
    \label{fig2}
\end{figure} 

For $f = 6$, $\Delta_3 = 3\Delta_1$, $\alpha = 1$ and $\Delta k' = 0$, the MI gain map in the normal-dispersion, blue-detuned quadrant ($k''_1 = 1, k''_3 = 2, \Delta_1 < 0$) is an exact mirror image of that in the conventional anomalous-dispersion, red-detuned quadrant ($k''_1 = -1, k''_3 = -2, \Delta_1 > 0$) [Figs.~\ref{fig2}(b) and \ref{fig2}(c)]. As indicated by the shaded operational domains in Fig.~\ref{fig2}(a), both initial MI (pink) and stable DKS formation (green) appear symmetrically across opposite dispersion--detuning landscapes, overcoming the classical Kerr dispersion barrier.

To reveal the analytical structure of these localized states, we derive the variational double-balance conditions in the cascaded limit ($\mathcal{R} \to 0$; see Secs.~S4 and S5 of the Supplemental Material). Unlike conventional cubic Kerr solitons with a $\mathrm{sech}(\tau/\tau_0)$ field envelope, balance between second-order dispersion and fifth-order cascaded nonlinearity stabilizes a square-root hyperbolic-secant envelope:
\begin{equation}
    u(\tau) = A_0 \mathrm{sech}^{1/2}\left(\frac{\tau}{\tau_0}\right),
    \label{eq_sech_half}
\end{equation}
whose intensity profile $|u(\tau)|^2 = I_0\mathrm{sech}(\tau/\tau_0)$ yields a full width at half maximum (FWHM) of $T_{\mathrm{FWHM}} = 2\tau_0\ln(2+\sqrt{3}) \approx 2.6339\,\tau_0$ (distinct from $2\ln(1+\sqrt{2}) \approx 1.7627$ for standard $\mathrm{sech}^2$-intensity Kerr solitons). Matching the conservative phase-balance terms gives the morphological double-balance conditions:
\begin{equation}
    \tau_0^2 = -\frac{k''_1}{8\Delta_1}, \qquad \frac{3k''_1}{8\tau_0^2} + \hat{Q} A_0^4 = 0,
    \label{eq_double_balance}
\end{equation}
while integrating the real part of the stationary equation over $\tau$ yields the global dissipative energy balance:
\begin{equation}
    f\cos\phi_0 = \eta\left(A_0 - \frac{1}{2}\hat{P}A_0^5\right), \qquad \eta = \frac{\pi\sqrt{2\pi}}{\Gamma^2(1/4)} \approx 0.5991,
    \label{eq_energy_balance}
\end{equation}
where $\phi_0$ is the locking phase and $\Gamma(\cdot)$ is the Gamma function. Under $\mathcal{T}$, simultaneous sign inversion of $k''_1$, $\Delta_1$, and the odd-parity EQN $\hat{Q}$ leaves both $\tau_0$ and $A_0$ invariant, while the even parity of $\hat{P}$ preserves the energy balance with $\phi_0 \to -\phi_0$. This analytical framework confirms that mutually conjugate bright solitons are rigorously supported across both normal and anomalous dispersion regimes.

\section{Dual-Color Solitons Formation, Existence Maps and Variational Scaling}

\begin{figure}[htb!]
	\centering
	\includegraphics[width=\linewidth]{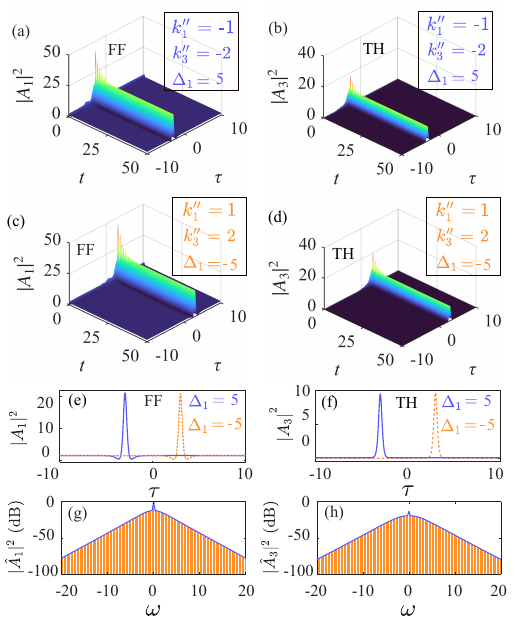}
    \caption{Symmetry-protected temporal and spectral characteristics of dual-color solitons for $k''_1 \cdot k''_3 > 0$ at $\Delta_3 = 3\Delta_1$ ($f = 6$, $\alpha = 1$, $\Delta k' = 0$). (a), (b) Temporal evolutions of the FF ($|A_1|^2$) and TH ($|A_3|^2$) fields in the anomalous-dispersion, red-detuned regime ($k''_1 = -1, k''_3 = -2, \Delta_1 = 5$). (c), (d) Parallel evolutions for the normal-dispersion, blue-detuned regime ($k''_1 = 1, k''_3 = 2, \Delta_1 = -5$). (e), (f) Overlaid stationary temporal intensity profiles of the FF and TH fields across both regimes (horizontally offset for clarity). (g), (h) Corresponding overlaid power spectra $|\hat{A}_1|^2$ and $|\hat{A}_3|^2$ on a logarithmic scale.}
  \label{fig3}
\end{figure}

To corroborate our analytical framework in the cascaded limit ($\mathcal{R} \to 0$), Fig.~\ref{fig3} contrasts full coupled-LLE simulations without intrinsic SPM and XPM perturbations between the anomalous-dispersion, red-detuned regime ($k''_1 = -1$, $k''_3 = -2$, $\Delta_1 = 5$) and the conjugate normal-dispersion, blue-detuned regime ($k''_1 = 1$, $k''_3 = 2$, $\Delta_1 = -5$) for $f = 6$, $\alpha = 1$, $\Delta_3 = 3\Delta_1$, and zero group-velocity mismatch ($\Delta k' = 0$). In both opposite dispersion--detuning landscapes, the TH field co-propagates synchronously with the FF bright soliton core as a chirp-free localized pulse without shedding dispersive radiation [Figs.~\ref{fig3}(a)--\ref{fig3}(f)]. Moreover, their logarithmic power spectra overlap identically across the entire bandwidth [Figs.~\ref{fig3}(g) and \ref{fig3}(h)], confirming exact $\mathcal{T}$ invariance in the full spatiotemporal dynamics.

\begin{figure*}[htb!]
	\centering
	\includegraphics[width=0.95\linewidth]{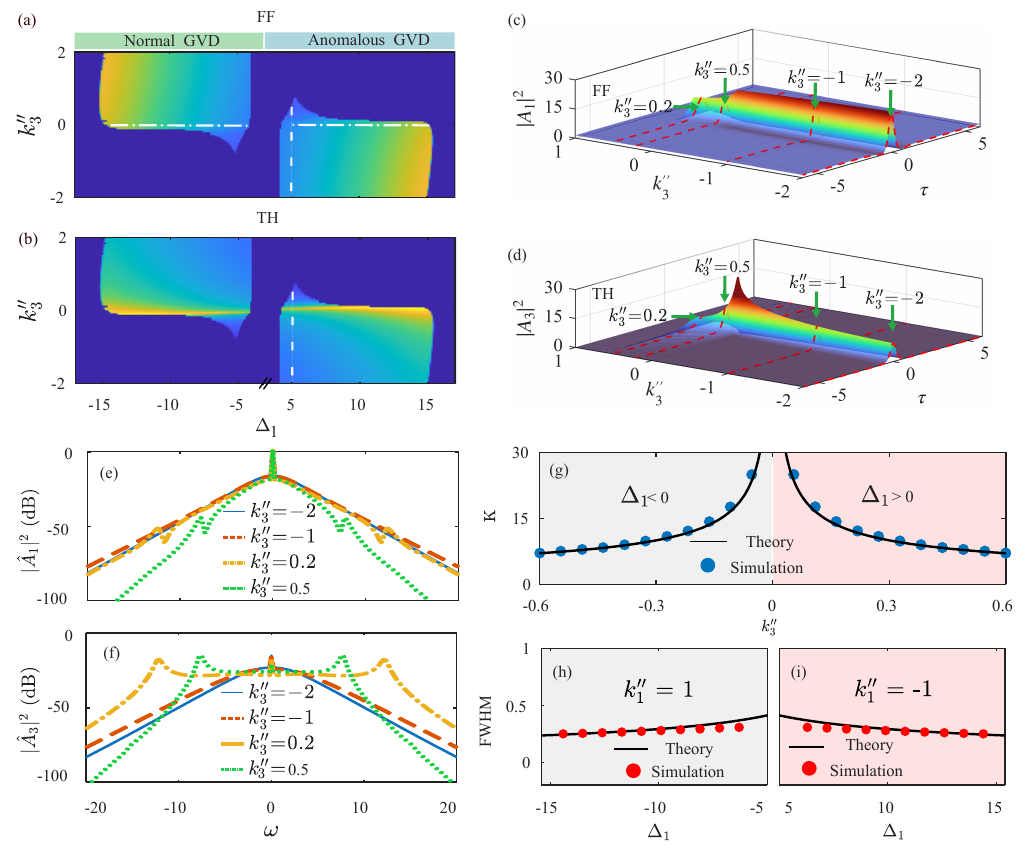}
     \caption{Symmetry-protected existence domains and scaling laws of dual-color solitons. (a), (b) Peak-intensity maps of the FF and TH fields in the $(\Delta_1, k''_3)$ parameter space ($k''_1 = 1$ for $\Delta_1 < 0$; $k''_1 = -1$ for $\Delta_1 > 0$). (c), (d) Stationary temporal profiles of the FF and TH fields tuned along the vertical white dashed trajectories in (a) and (b). (e), (f) Corresponding power spectra at representative $k''_3$ values, highlighting the resilient FF soliton core and the TH flat-top transition with dispersive-wave (DW) emission for $k''_3 > 0$. (g)--(i) Quantitative comparison between simulations (circles) and analytical predictions (black curves): (g) DW wavenumber $K$ versus $k''_3$, and (h), (i) soliton FWHM versus $\Delta_1$ along the horizontal white dash-dotted lines in (a).}
    \label{fig4}
\end{figure*}

To map the global stability boundaries, Figs.~\ref{fig4}(a) and \ref{fig4}(b) display the FF and TH peak intensities across the $(\Delta_1, k''_3)$ parameter space. Two mirror-symmetric soliton existence domains emerge in diametrically opposite quadrants: the blue-detuned regime ($\Delta_1 < 0, k''_1 = 1$) resides predominantly in the $k''_3 > 0$ half-plane, whereas the red-detuned regime ($\Delta_1 > 0, k''_1 = -1$) occupies the $k''_3 < 0$ half-plane. Thus, dual-color soliton existence is governed not by the absolute sign of the host dispersion, but by the synchronized pairing of dispersion and detuning.

While same-sign dispersion ($k''_1 \cdot k''_3 > 0$) preserves canonical solitary profiles, tuning $k''_3$ across zero into the opposite-sign regime ($k''_1 \cdot k''_3 < 0$) reshapes the TH waveform [Figs.~\ref{fig4}(c) and \ref{fig4}(d)]. Along the vertical trajectories in Figs.~\ref{fig4}(a) and \ref{fig4}(b), the FF pulse retains its localized solitary core across the entire range, whereas the TH field transitions into a flat-top platicon accompanied by strong resonant dispersive-wave (DW) sidebands when $k''_3 \Delta_3 > 0$ [Figs.~\ref{fig4}(e) and \ref{fig4}(f)]. Figures~\ref{fig4}(g)--\ref{fig4}(i) quantitatively validate our analytical framework: the numerically extracted DW wavenumbers (blue circles) follow the phase-matching condition $K_\pm = \pm\sqrt{2\Delta_3/k''_3}$ (see Sec.~S6 of Supplemental Material), while the soliton FWHM (red circles) obeys the double-balance scaling $T_{\mathrm{FWHM}} = 2\ln(2+\sqrt{3})\sqrt{-k''_1/(8\Delta_1)}$ with minor deviations due to finite TH relaxation inertia. 

\section{Discussion}

While conventional DKSs are accessed via forward blue-to-red detuning scans, operating in the normal-dispersion, blue-detuned regime requires a reversed red-to-blue frequency sweep across $\Delta_1 < 0$ (see Sec.~S10 of the Supplemental Material). Starting from weak noise, the intracavity field evolves sequentially from a homogeneous CW state into modulationally unstable Turing patterns, transitions through a spatiotemporal chaotic regime, and spontaneously self-organizes into stable, mutually locked dual-color bright solitons. Crucially, this dynamical trapping produces synchronized, flat soliton steps in both the FF and TH intracavity powers, providing an unambiguous experimental signature for deterministic soliton formation without external seed pulses.

To establish operational viability in realistic microresonators, we evaluate the robustness of these symmetry-protected solitons against three primary physical perturbations:
\begin{enumerate}
    \item \textit{Intrinsic cubic Kerr effects ($\mathcal{R} > 0$).} Retaining all intrinsic SPM and XPM terms ($\gamma_1:\gamma_{31}:\gamma_{13}:\gamma_3 = 1:2:2:3$) in the normal-dispersion, blue-detuned regime ($k''_1 = 1$, $k''_3 = 2$, $\Delta_1 = -5$, $\Delta_3 = -15$), full simulations demonstrate that the cascaded EQN maintains robust bright-soliton trapping well beyond the strict $\mathcal{R} \to 0$ limit (see Sec.~S1 and Fig.~S1). Increasing $\mathcal{R}$ up to $\sim 0.06$ smoothly elevates the FF and TH peak intensities while preserving clean, synchronized soliton profiles. Only when $\mathcal{R}$ exceeds a critical threshold $\mathcal{R}_{\mathrm{crit}} \approx 0.076$ does self-focusing SPM overwhelm the cascaded quintic balance and collapse the pulse into a CW background.

    \item \textit{Group-velocity walk-off ($\Delta k' \neq 0$).} Finite temporal walk-off breaks strict invariance under $\mathcal{T}$ alone, but the full coupled system obeys a generalized spatiotemporal parity symmetry $\mathcal{T}'$ that combines $\mathcal{T}$ with simultaneous fast-time and walk-off inversion, $(\tau, \Delta k') \to (-\tau, -\Delta k')$ (see Sec.~S7). Within a finite walk-off window, mutual nonlinear attraction keeps the FF and TH pulses tightly bound at a common group velocity, inducing only a steady temporal drift and single-sided enhancement of TH dispersive-wave sidebands whose spectral asymmetry inverts cleanly with the sign of $\Delta k'$.

    \item \textit{Non-degenerate TH detuning ($\Delta_3 \neq 3\Delta_1$).} Even when thermal drift or dispersion engineering offsets the TH resonance from exact tripling ($\Delta_3 \neq 3\Delta_1$), strict $\mathcal{T}$ invariance remains intact provided both detunings invert simultaneously, $(\Delta_1, \Delta_3) \to (-\Delta_1, -\Delta_3)$ (see Sec.~S8). Rather than destabilizing the localized state, independent tuning of $\Delta_3$ acts as an additional control knob to tailor the phase-matched TH dispersive-wave frequency and extend the short-wavelength spectral span.
\end{enumerate}

Finally, these operating conditions are directly compatible with state-of-the-art wide-bandgap integrated platforms such as $\mathrm{Si_3N_4}$ and $\mathrm{SiO_2}$ microresonators (see Sec.~S9). Leveraging intermodal phase matching between a fundamental mode in the near-infrared (e.g., $1550~\mathrm{nm}$) and a higher-order mode in the visible ($517~\mathrm{nm}$) in high-$Q$ ($Q \sim 10^6$--$10^7$) waveguides, the required $\mathcal{R} < \mathcal{R}_{\mathrm{crit}}$ regime is reached at accessible continuous-wave pump powers ranging from submillawatt-to-hundred-milliwatt, with microheaters or dual-pump thermal control enabling independent tuning of $\Delta_1$ and $\Delta_3$.
\section{Conclusion}
In conclusion, we have shown that coherent TH feedback in doubly resonant Kerr microcavities overturns the classical restriction of bright DKSs to the anomalous-dispersion, red-detuned regime. By projecting the cascaded interaction onto an EQN with odd detuning parity paired with an even-parity nonlinear loss, the system acquires a rigorous mathematical invariance ($\mathcal{T}$ symmetry) under the simultaneous sign inversion of chromatic dispersion and cavity detunings. This parity-driven phase compensation deterministically unlocks stable, dual-color bright solitons in the conventionally forbidden normal-dispersion and blue-detuned landscapes. Crucially, this nonlinear trapping persists against realistic perturbations including intrinsic SPM, temporal walk-off, and detuning mismatch, and is readily accessible in wide-bandgap platforms such as $\mathrm{Si_3N_4}$ microresonators. By decoupling soliton formation from the sign of host material dispersion, our work establishes cascaded harmonic engineering as a versatile route toward broadband chip-scale frequency combs in the visible and ultraviolet spectral regions.

\begin{backmatter}
\bmsection{Funding}National Natural Science Foundation of China (62375001, 62175116); Talent start-up fund of Anhui University (S020318030/009), Overseas talent project of Ministry of Education (S202518001/002), Anhui Provincial Department of Education Outstanding Scientific Research and Innovation Team Project (2025AHGXZK10012).

\bmsection{Acknowledgment} The authors thank Yuehui Ma for the discussion.

\bmsection{Disclosures} The authors declare no conflicts of interest.

\bmsection{Data Availability Statement} Data underlying the results presented in this paper are not publicly available at this time but may be obtained from the authors upon reasonable request.
.

\bmsection{Supllemental document} See Supplement Material for supporting content.

\end{backmatter}
\putbib[newlibrary] 
\end{bibunit}

\clearpage    
\onecolumn   
\begin{bibunit}[unsrt]
\setcounter{equation}{0}
\setcounter{figure}{0}
\setcounter{table}{0}
\setcounter{section}{0}
\setcounter{page}{1}

\renewcommand{\theequation}{S\arabic{equation}}
\renewcommand{\thefigure}{S\arabic{figure}}
\renewcommand{\thetable}{S\arabic{table}}
\renewcommand{\thesection}{S\arabic{section}}
\renewcommand{\thepage}{S\arabic{page}}

\makeatletter
\renewcommand{\theHequation}{S\arabic{equation}}
\renewcommand{\theHfigure}{S\arabic{figure}}
\renewcommand{\theHtable}{S\arabic{table}}
\renewcommand{\theHsection}{S\arabic{section}}
\makeatother

\begin{center}
  {\large\bfseries\setlength{\baselineskip}{16pt}
    Supplemental Material for ``Symmetry-Protected Dissipative Kerr Solitons in Doubly Resonant Cavities via Third-Harmonic Coupling''\par}
  
  \vspace{1.2em}

  {\small $^{*}$Contact author: zhiqiangwang@ahu.edu.cn\par}
\end{center}
\vspace{1.5em}

This Supplemental Material provides full analytical derivations and supporting numerical results for the main text: \\
    \noindent\hspace*{2em} (1) Coupled LLEs, Adiabatic Elimination, and Kerr Dominance Criterion, \\
    \noindent\hspace*{2em} (2) Continuous-Wave (CW) Steady-State Solutions, \\
    \noindent\hspace*{2em} (3) Linear Modulation Instability (MI) Analysis, \\
    \noindent\hspace*{2em} (4) Variational Derivation of Analytical Double-Balance Conditions, \\
    \noindent\hspace*{2em} (5) Exact $\mathrm{sech}^{1/2}$ Pulse Profile and Full-Width at Half-Maximum Scaling Law, \\
    \noindent\hspace*{2em} (6) Phase-Matching Mechanism for Third-Harmonic Dispersive-Wave Emission, \\
    \noindent\hspace*{2em} (7) Robustness of Symmetry-Protected Solitons against Group-Velocity Walk-Off ($\Delta k' \neq 0$), \\
    \noindent\hspace*{2em} (8) Symmetry-Protected Dynamics and Dispersive-Wave Tunability for $\Delta_3 \neq 3\Delta_1$, \\
    \noindent\hspace*{2em} (9) Experimental Feasibility in Wide-Bandgap Integrated Microresonators, \\
    \noindent\hspace*{2em} (10) Reversed-Scan Excitation Dynamics and Synchronized Soliton Steps.

\setboolean{displaycopyright}{false} 

\maketitle

\section{Coupled LLEs, Adiabatic Elimination, and Kerr Dominance Criterion}

In realistic $\chi^{(3)}$ microresonators, the coherent interaction between the fundamental frequency (FF) and third-harmonic (TH) fields coexists with intrinsic self-phase modulation (SPM) and cross-phase modulation (XPM). Retaining all third-order Kerr terms, the full spatiotemporal dynamics are governed by the normalized coupled Lugiato--Lefever equations (LLEs) \cite{hansson2023modeling,leo2016frequency}:

\begin{align}
    \frac{\partial A_1}{\partial t} &= -(1 + i\Delta_1)A_1 - i\frac{k_1''}{2}\frac{\partial^2 A_1}{\partial \tau^2} + i\gamma_1 |A_1|^2 A_1 + i\gamma_{13} |A_3|^2 A_1 + i(A_1^*)^2 A_3 + f
    \tag{S1},\label{S1} \\
    \frac{\partial A_3}{\partial t} &= -(\alpha + i\Delta_3)A_3 - \Delta k' \frac{\partial A_3}{\partial \tau} - i\frac{k_3''}{2}\frac{\partial^2 A_3}{\partial \tau^2} + i\gamma_3 |A_3|^2 A_3 + i\gamma_{31} |A_1|^2 A_3 + iA_1^3
     \tag{S2},\label{S2}
\end{align}
where $A_{1,3}$ are the normalized slowly varying envelopes of the FF and TH fields, $t$ is the slow-time variable, and $\tau$ is the fast-time variable. The parameter $\alpha = \kappa_3/\kappa_1$ denotes the ratio of the TH cavity decay rate to the FF decay rate, $\Delta_{1,3}$ represent the cavity detunings, $k_{1,3}''$ are the group-velocity dispersion (GVD) coefficients, $\Delta k'$ is the group-velocity mismatch (GVM), and $f$ stands for the dimensionless pump amplitude. The dimensionless coefficients $\gamma_1, \gamma_3, \gamma_{13}, \gamma_{31}$ quantify the intrinsic SPM and XPM strengths normalized to the THG coupling coefficient.

When the system exhibits a large phase mismatch ($|\Delta_3| \gg 1$) or high cavity dissipation ($\alpha \gg 1$) at the TH frequency, a strict timescale separation is induced wherein the TH field relaxes to its local equilibrium much faster than the FF field evolves. This temporal disparity justifies adiabatic elimination of the TH dynamics ($\partial A_3/\partial t \approx 0$). Neglecting walk-off ($\Delta k' \approx 0$) and weak TH dispersion, Eq.~(\ref{S2}) reduces to an algebraic relation:

\begin{equation}
    \left[\alpha + i(\Delta_3 - \gamma_{31}|A_1|^2 - \gamma_3 |A_3|^2)\right]A_3 \approx iA_1^3. \tag{S3}
\end{equation}
In the cascaded regime where $|A_3|^2 \sim \mathcal{O}\!\left(|A_1|^6/(\alpha^2 + \Delta_3^2)\right)$, the TH self-phase modulation $\gamma_3 |A_3|^2$ is subleading compared with $\gamma_{31}|A_1|^2$, yielding the instantaneously slaved TH field:

\begin{equation}
    A_3(\tau) \approx \frac{iA_1^3(\tau)}{\alpha + i\tilde{\Delta}_3}, \qquad \tilde{\Delta}_3 = \Delta_3 - \gamma_{31}|A_1|^2 \tag{S4},\label{S4}
\end{equation}
Substituting Eq.~(\ref{S4}) back into Eq.~(\ref{S1}) projects the cascaded THG interaction onto the FF field. Expanding $\tilde{\Delta}_3$ to leading order in the cascaded limit ($|\Delta_3| > \gamma_{31}|A_1|^2$) and retaining terms up to fifth order in field amplitude yields a generalized single-field LLE:

\begin{equation}
    \frac{\partial A_1}{\partial t} = -(1 + i\Delta_1)A_1 - i\frac{k_1''}{2}\frac{\partial^2 A_1}{\partial \tau^2} + i\gamma_1 |A_1|^2 A_1 + (\hat{P} + i\hat{Q})|A_1|^4 A_1 + \mathcal{O}(|A_1|^6 A_1) + f
     \tag{S5},\label{S5}
\end{equation}
where the cascaded feedback manifests as an effective nonlinear loss $\hat{P}$ and an effective quintic nonlinearity (EQN) $\hat{Q}$:

\begin{equation}
    \hat{P} = \frac{-\alpha}{\alpha^2 + \Delta_3^2}, \qquad \hat{Q} = \frac{\Delta_3}{\alpha^2 + \Delta_3^2}. \tag{S6}
\end{equation}
Note that the XPM contributions ($\gamma_{31}$ and $\gamma_{13}$) enter only at seventh order $\mathcal{O}(|A_1|^6 A_1)$ and are strongly suppressed when $|\Delta_3| \gtrsim \alpha$.

To quantify when the cascaded EQN dominates over intrinsic cubic SPM ($\gamma_1 |A_1|^2 A_1$) for a localized state of peak intensity $I_0 = |A_0|^2$, we compare their respective nonlinear phase shifts. In the normal-dispersion ($k_1'' > 0$), blue-detuned ($\Delta_1 < 0$) regime, the negative EQN ($\hat{Q} < 0$ for $\Delta_3 < 0$) must overcome self-focusing SPM ($\gamma_1 > 0$) to provide a net defocusing phase shift ($|\hat{Q}|I_0^2 > \gamma_1 I_0$), defining the dimensionless control parameter:

\begin{equation}
    \mathcal{R} \equiv \frac{\gamma_1}{|\hat{Q}|I_0} = \frac{\gamma_1(\alpha^2 + \Delta_3^2)}{|\Delta_3|I_0} \ll 1. \tag{S7}
\end{equation}
This ratio is minimized at $|\Delta_3| = \alpha$, corresponding to a threshold intensity $I_{0,\mathrm{th}} = \gamma_1 \alpha$ for phase-shift reversal. In the ideal cascaded limit ($\mathcal{R} \to 0$), Eq.~(\ref{S5}) recovers Eq.~(1) of the main text.

Full numerical simulations of Eqs.~(\ref{S1})--(\ref{S2}) retaining all intrinsic SPM and XPM terms ($\gamma_1:\gamma_{31}:\gamma_{13}:\gamma_3 = 1:2:2:3$) in the normal-dispersion, blue-detuned regime ($k_1'' = 1$, $k_3'' = 2$, $\Delta_1 = -5$, $\Delta_3 = -15$, $\alpha = 1$, $f = 6$; Fig.~S1) confirm that localized states persist across a finite $\mathcal{R}$ window. Increasing $\mathcal{R}$ from $0.00$ to $0.06$ smoothly increases both $|A_1|^2$ and $|A_3|^2$ peak intensities while maintaining synchronized waveforms and smooth spectral envelopes without dispersive-wave shedding, before collapsing into a CW background above the critical threshold $\mathcal{R}_{\mathrm{crit}} \approx 0.076$.

\begin{figure}[htbp]
\centering
\includegraphics[width=\linewidth]{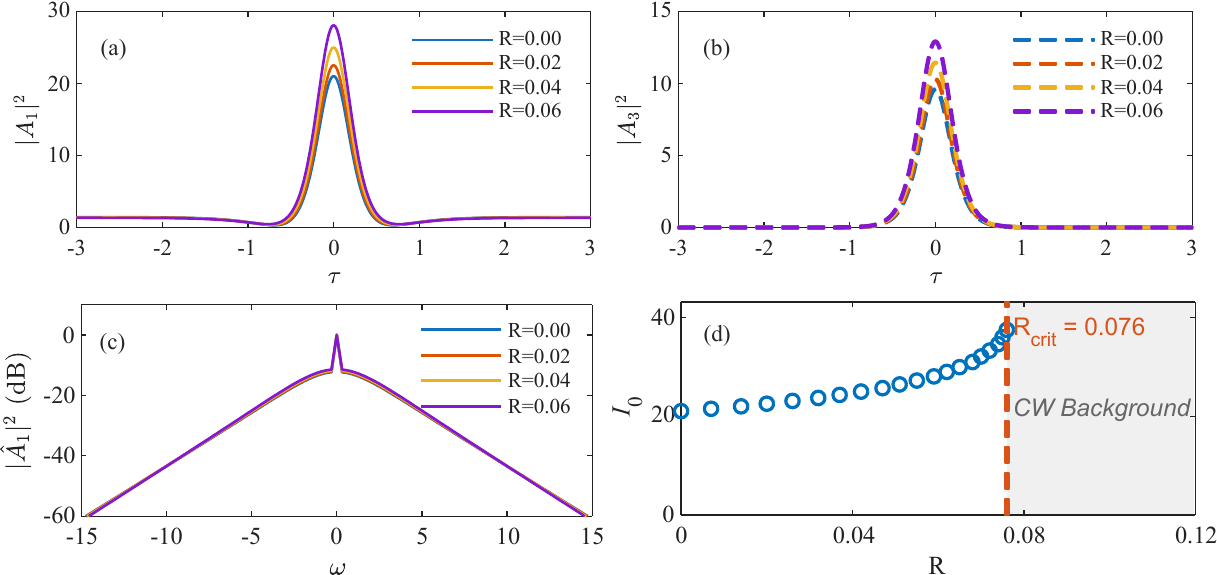}
\caption{Numerical validation of dual-color bright soliton persistence in the presence of full intrinsic SPM and XPM perturbations ($\gamma_1:\gamma_{31}:\gamma_{13}:\gamma_3 = 1:2:2:3$) in the normal-dispersion, blue-detuned regime ($k_1'' = 1$, $k_3'' = 2$, $\Delta_1 = -5$, $\Delta_3 = -15$, $\alpha = 1$, and $f = 6$). (a) Steady-state fundamental temporal intensity profiles $|A_1|^2$ and (b) corresponding third-harmonic temporal intensity profiles $|A_3|^2$ for $\mathcal{R} = 0.00, 0.02, 0.04$, and $0.06$. (c) Corresponding fundamental power spectra $|\hat{A}_1|^2$ in dB. (d) Extracted steady-state peak intensity $I_0$ versus $\mathcal{R}$ (circles), identifying a critical breakdown threshold $\mathcal{R}_{\mathrm{crit}} = 0.076$ (vertical dashed line) beyond which localized states collapse into the continuous-wave (CW) background (shaded region).}
\label{fig:S1}
\end{figure}

\section{Continuous-Wave (CW) Steady-State Solutions}

In the cascaded limit ($\mathcal{R} \to 0$), setting $\partial A_{1,s}/\partial t = \partial A_{1,s}/\partial \tau = 0$ links the homogeneous CW intensities $I_1 = |A_{1,s}|^2$ and $I_3 = |A_{3,s}|^2$ to the normalized pump power $f^2$ via:

\begin{equation}
    I_3 = \frac{I_1^3}{\alpha^2 + \Delta_3^2}, \qquad f^2 = (1 + \Delta_1^2)I_1 + \frac{2(\alpha - \Delta_1\Delta_3)}{\alpha^2 + \Delta_3^2}I_1^3 + \frac{1}{\alpha^2 + \Delta_3^2}I_1^5
     \tag{S8}, \label{S8}
\end{equation}
Equation~(\ref{S8}) governs the CW bistability curves in Fig.~2(a) of the main text and exhibits exact mirror invariance under simultaneous sign inversion $(\Delta_1, \Delta_3) \to (-\Delta_1, -\Delta_3)$.

\section{Linear Modulation Instability (MI) Analysis}

In the cascaded regime ($\mathcal{R} \ll 1$), linearizing Eqs.~(\ref{S1})--(\ref{S2}) (with Kerr coefficients set to zero in the $\mathcal{R} \to 0$ limit) around a homogeneous CW state $(A_{1,s}, A_{3,s})$ with harmonic perturbations:

\begin{equation}
    A_1(t,\tau) = A_{1,s} + u e^{\lambda t + iK\tau} + v^* e^{\lambda^* t - iK\tau}, \qquad A_3(t,\tau) = A_{3,s} + p e^{\lambda t + iK\tau} + q^* e^{\lambda^* t - iK\tau}, \tag{S9}
\end{equation}
where $\lambda$ is the complex growth rate and $K$ is the perturbation wavenumber, yields the linearized equations:

\begin{align}
    \lambda u &= -(1 + i\Delta_1)u - i\frac{k_1''}{2}K^2 u + 2i A_{3,s} A_{1,s}^* v + i(A_{1,s}^*)^2 p, \nonumber \\
    \lambda^* v &= -(1 - i\Delta_1)v + i\frac{k_1''}{2}K^2 v - 2i A_{3,s}^* A_{1,s} u - i A_{1,s}^2 q, \nonumber \\
    \lambda p &= -(\alpha + i\Delta_3)p - i\Delta k' K p - i\frac{k_3''}{2}K^2 p + 3i A_{1,s}^2 u, \nonumber \\
    \lambda^* q &= -(\alpha - i\Delta_3)q + i\Delta k' K q + i\frac{k_3''}{2}K^2 q - 3i (A_{1,s}^*)^2 v. \tag{S10}
\end{align}
In matrix form $\lambda \mathbf{v} = M(K)\mathbf{v}$ with $\mathbf{v} = (u, v, p, q)^T$, the $4\times 4$ Jacobian matrix is:

\begin{equation}
    M(K) = \begin{pmatrix}
    \Delta_u & 2i A_{3,s} A_{1,s}^* & i(A_{1,s}^*)^2 & 0 \\
    -2i A_{3,s}^* A_{1,s} & \Delta_v & 0 & -i A_{1,s}^2 \\
    3i A_{1,s}^2 & 0 & \Delta_p & 0 \\
    0 & -3i (A_{1,s}^*)^2 & 0 & \Delta_q
    \end{pmatrix}, \tag{S11}
\end{equation}
with diagonal entries $\Delta_u = -(1 + i\Delta_1) - i\frac{k_1''}{2}K^2$, $\Delta_v = -(1 - i\Delta_1) + i\frac{k_1''}{2}K^2$, $\Delta_p = -(\alpha + i\Delta_3) - i\Delta k' K - i\frac{k_3''}{2}K^2$, and $\Delta_q = -(\alpha - i\Delta_3) + i\Delta k' K + i\frac{k_3''}{2}K^2$.

Under the transformation $\mathcal{T}: (k_{1,3}'', \Delta_{1,3}) \to (-k_{1,3}'', -\Delta_{1,3})$ at $\Delta k' = 0$, the CW steady states map to $(A_{1,s}^*, A_{3,s}^*)$ and the diagonal entries satisfy $\Delta_{u,v,p,q}' = \Delta_{u,v,p,q}^*$, so the transformed matrix satisfies:

\begin{equation}
    M'(K) = U M^*(K) U^{-1}, \qquad U = \mathrm{diag}(1, -1, 1, -1). \tag{S12}
\end{equation}
Because similarity transformations preserve eigenvalues up to complex conjugation ($\lambda \to \lambda^*$), the MI gain $G(K) = \max \mathrm{Re}[\lambda(K)]$ is identical across inverted dispersion--detuning landscapes (with $K \to -K$ included when $\Delta k' \neq 0$).

\section{Variational Derivation of Analytical Double-Balance Conditions}

Substituting the stationary ansatz $A_1(\tau, t) = u(\tau)e^{i\phi_0}$ into Eq.~(1) of the main text, where $u(\tau)$ is a real localized profile and $\phi_0$ is the locking phase relative to $f$, gives:

\begin{equation}
    -(1 + i\Delta_1)u - i\frac{k_1''}{2}\frac{d^2 u}{d\tau^2} + (\hat{P} + i\hat{Q})u^5 + f e^{-i\phi_0} = 0. \tag{S13}
    \label{S13}
\end{equation}
Separating conservative dispersion--nonlinearity balance from dissipative power balance yields the conservative equation:

\begin{equation}
    \frac{k_1''}{2}\frac{d^2 u}{d\tau^2} + \Delta_1 u - \hat{Q} u^5 = 0. 
    \tag{S14}
    \label{S14}
\end{equation}
Using $\frac{d^2}{d\tau^2}\,\mathrm{sech}^{1/2}(\tau/\tau_0) = \frac{1}{4\tau_0^2}\,\mathrm{sech}^{1/2}(\tau/\tau_0) - \frac{3}{4\tau_0^2}\,\mathrm{sech}^{5/2}(\tau/\tau_0)$ and matching powers of $\mathrm{sech}(\tau/\tau_0)$ in Eq.~(\ref{S14}) gives the morphological double-balance conditions:

\begin{equation}
    \tau_0^2 = -\frac{k_1''}{8\Delta_1}, \qquad \frac{3k_1''}{8\tau_0^2} + \hat{Q} A_0^4 = 0, \tag{S15}
\end{equation}
requiring $k_1''\Delta_1 < 0$ and $\hat{Q}\Delta_1 > 0$. Multiplying Eq.~(\ref{S13}) by $u(\tau)$, taking the real part, and integrating over $\tau \in (-\infty, +\infty)$ yields:

\begin{equation}
    \int_{-\infty}^{+\infty} (u^2 - \hat{P}u^6)\,d\tau = f\cos\phi_0 \int_{-\infty}^{+\infty} u\,d\tau. \tag{S16}
\end{equation}
Evaluating the integrals for $u(\tau) = A_0\,\mathrm{sech}^{1/2}(\tau/\tau_0)$ via $\int_{-\infty}^{+\infty} \mathrm{sech}(x)\,dx = \pi$, $\int_{-\infty}^{+\infty} \mathrm{sech}^3(x)\,dx = \pi/2$, and $\int_{-\infty}^{+\infty} \mathrm{sech}^{1/2}(x)\,dx = \Gamma^2(1/4)/\sqrt{2\pi} \approx 5.2441$ gives the global energy balance:

\begin{equation}
    f\cos\phi_0 = \eta\left(A_0 - \frac{1}{2}\hat{P}A_0^5\right), \qquad \eta = \frac{\pi\sqrt{2\pi}}{\Gamma^2(1/4)} \approx 0.5991. \tag{S17}
\end{equation}
Under $\mathcal{T}$, $\tau_0$ and $A_0$ remain invariant while $\phi_0 \to -\phi_0$.

\section{Exact \texorpdfstring{$\mathrm{sech}^{1/2}$}{sech(1/2)} Pulse Profile and Full-Width at Half-Maximum Scaling Law}

For a localized ansatz $u(\tau) = A_0\,\mathrm{sech}^n(\tau/\tau_0)$ with $u(\pm\infty) \to 0$, $\frac{d^2 u}{d\tau^2}$ generates terms proportional to $\mathrm{sech}^n(\tau/\tau_0)$ and $\mathrm{sech}^{n+2}(\tau/\tau_0)$, whereas the quintic term scales as $\mathrm{sech}^{5n}(\tau/\tau_0)$. Matching the leading singularity exponents gives:

\begin{equation}
    n + 2 = 5n \implies n = \frac{1}{2}, \tag{S18}
\end{equation}
establishing the square-root hyperbolic-secant envelope and intensity profile:

\begin{equation}
    u(\tau) = A_0\,\mathrm{sech}^{1/2}\!\left(\frac{\tau}{\tau_0}\right), \qquad I(\tau) = |u(\tau)|^2 = I_0\,\mathrm{sech}\!\left(\frac{\tau}{\tau_0}\right), \tag{S19}
\end{equation}
where $I_0 = |A_0|^2$. From $I(T_{\mathrm{FWHM}}/2) = I_0/2$, the full width at half maximum is:

\begin{equation}
    T_{\mathrm{FWHM}} = 2\tau_0\,\mathrm{arccosh}(2) \approx 2.6339\,\tau_0, \tag{S20}
\end{equation}
distinct from $2\ln(1+\sqrt{2})\approx 1.7627$ for conventional $\mathrm{sech}^2$-intensity Kerr solitons.

\section{Phase-Matching Mechanism for Third-Harmonic Dispersive-Wave Emission}

In the steady state ($\partial_t A_3 = 0$) with $A_1^3$ acting as a prescribed nonlinear driving source and negligible TH SPM, Eq.~(\ref{S2}) reduces to a linear inhomogeneous equation:

\begin{equation}
    \left[(\alpha + i\Delta_3) + \Delta k'\frac{\partial}{\partial\tau} + i\frac{k_3''}{2}\frac{\partial^2}{\partial\tau^2}\right]A_3 = iA_1^3. \tag{S21}
\end{equation}
Applying the Fourier transform ($\partial_\tau \to iK$, $\partial_\tau^2 \to -K^2$) gives the spectral transfer relation:

\begin{equation}
    A_{3,K} = \frac{i\widetilde{A_1^3}(K)}{\alpha + i\left(\Delta_3 + \Delta k' K - \frac{k_3''}{2}K^2\right)}, \qquad |A_{3,K}|^2 = \frac{|\widetilde{A_1^3}(K)|^2}{\alpha^2 + \left(\Delta_3 + \Delta k' K - \frac{k_3''}{2}K^2\right)^2}. \tag{S22}
\end{equation}
Resonant dispersive-wave (DW) peaks occur where the imaginary part of the denominator vanishes ($\Delta_3 + \Delta k' K - \frac{k_3''}{2}K^2 = 0$), yielding \cite{bengel2026second}:

\begin{equation}
    K_{\pm} = \frac{\Delta k' \pm \sqrt{(\Delta k')^2 + 2k_3''\Delta_3}}{k_3''}, \tag{S23},\label{S23}
\end{equation}
with real solutions requiring $(\Delta k')^2 + 2k_3''\Delta_3 > 0$, and simplifying to $K_{\pm} = \pm\sqrt{2\Delta_3/k_3''}$ (for $k_3''\Delta_3 > 0$) when $\Delta k' = 0$.

\section{Robustness of Symmetry-Protected Solitons Against Group-Velocity Walk-Off ($\Delta k' \neq 0$)}

In practical microresonator implementations, intermodal dispersion inevitably introduces a nonzero GVM ($\Delta k' \neq 0$) between the FF and TH fields. To substantiate the robustness of our symmetry-protected paradigm against realistic walk-off perturbations (as noted in the main text), we examine the coupled spatiotemporal dynamics in the presence of GVM. Under the generalized transformation $\mathcal{T}'$: $(k''_{1,3}, \Delta_{1,3}, \Delta k') \to (-k''_{1,3}, -\Delta_{1,3}, -\Delta k')$, Eq.~(\ref{S2}) remains strictly invariant under time-reversal reflection $\tau \to -\tau$. When $\Delta k'$ is held fixed across the two conjugate dispersion--detuning configurations, however, GVM acts as a controlled symmetry-breaking perturbation that induces distinctive dual-domain distortions while preserving localized soliton trapping.

\begin{figure*}[t!]
	\centering
	\includegraphics[width=\linewidth]{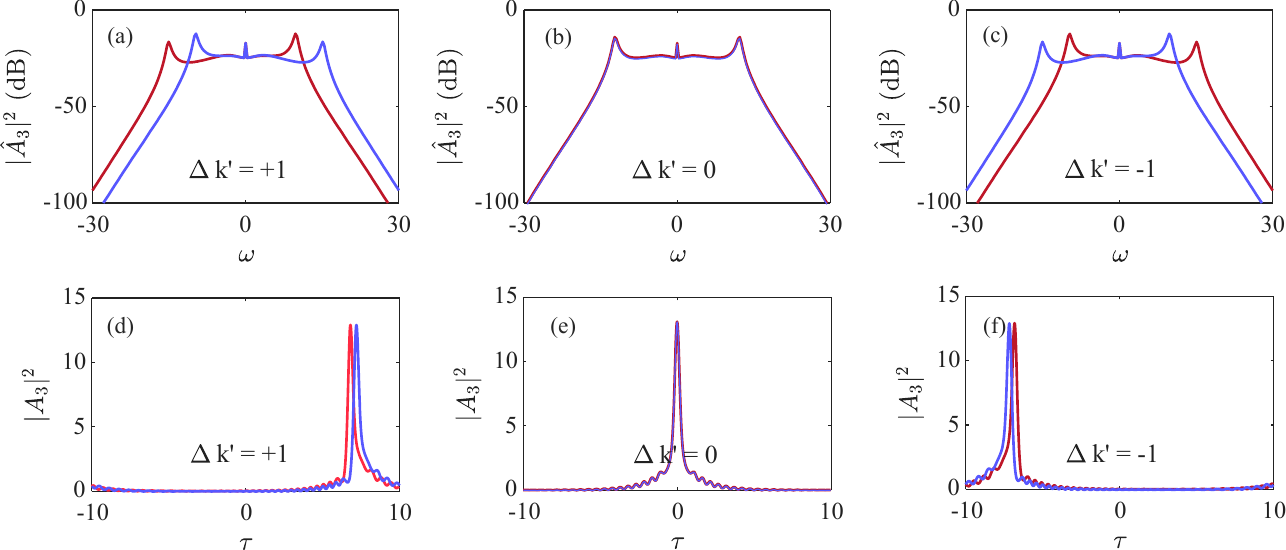}
    \caption{Impact of group-velocity mismatch ($\Delta k'$) on TH platicon and dispersive-wave characteristics.
    (a)--(c) Normalized TH power spectra $|\hat{A}_3|^2$ versus normalized frequency $\omega$ for $\Delta k' = +1$, $0$, and $-1$, respectively.
    (d)--(f) Corresponding steady-state temporal intensity profiles $|A_3|^2$ in the fast-time frame $\tau$. Red traces: Conventional anomalous-FF-GVD, red-detuned regime ($k_1'' = -1$, $k_3'' = 0.2$, $\Delta_1 = 5$). Blue traces: Symmetry-protected normal-FF-GVD, blue-detuned regime ($k_1'' = 1$, $k_3'' = -0.2$, $\Delta_1 = -5$). All simulations are performed at fixed detuning ratio $\Delta_3 = 3\Delta_1$ with $k_1'' \cdot k_3'' < 0$.} 
  \label{figS1}
\end{figure*}

Figure~\ref{figS1} compares the steady-state TH spectral and temporal profiles across the two conjugate regimes for $\Delta k' = +1$, $0$, and $-1$ at fixed $\Delta_3 = 3\Delta_1$. In the ideal zero-walk-off limit ($\Delta k' = 0$) [Figs.~\ref{figS1}(b) and \ref{figS1}(e)], both configurations generate a flat-top TH platicon flanked by symmetric dispersive-wave (DW) sidebands, accompanied by a temporally symmetric pulse centered at $\tau = 0$. The exact overlap of the red and blue traces confirms that the $\mathcal{T}$ invariance holds rigorously even in the cross-dispersion regime ($k_1'' \cdot k_3'' < 0$).

Introducing a nonzero GVM ($\Delta k' \neq 0$) lifts this degeneracy in a highly structured manner [Figs.~\ref{figS1}(a), \ref{figS1}(c), \ref{figS1}(d), and \ref{figS1}(f)]. In the temporal domain, $\Delta k' = +1$ ($\Delta k' = -1$) induces an identical group-velocity drift of the trapped TH pulse toward positive (negative) $\tau$ with asymmetric oscillatory tails, regardless of the dispersion signs. In sharp contrast, the spectral domain exhibits opposite symmetry breaking. For $\Delta k' = +1$, the blue-shifted DW peak ($\omega > 0$) is selectively amplified in the anomalous-FF-GVD regime (red trace), whereas the red-shifted DW peak ($\omega < 0$) is enhanced in the normal-FF-GVD regime (blue trace). Reversing the walk-off sign to $\Delta k' = -1$ inverts both spectral asymmetries.

This coexisting co-directional temporal drift and anti-symmetric spectral shift is quantitatively governed by Eq.~(\ref{S23}). Because $k_3'' \Delta_3 > 0$ is identical in both configurations, the square-root discriminant in Eq.~(\ref{S23}) remains invariant, whereas the sign inversion of the denominator $k_3''$ flips the center-of-mass frequency offset $\Delta K_{\mathrm{offset}} = \Delta k'/k_3''$ of the resonant DW pair $K_\pm$. Meanwhile, the temporal walk-off velocity is dictated solely by the first-order advection term $\Delta k' \partial_\tau A_3$ in Eq.~(\ref{S2}), which is insensitive to the dispersion signs. Importantly, stable dual-color localization persists across a finite window of $|\Delta k'|$ before excessive walk-off eventually destabilizes the bound state into spatiotemporal chaos, demonstrating strong tolerance to fabrication-induced group-velocity mismatch.

\section{Symmetry-Protected Dynamics and Dispersive-Wave Tunability for $\Delta_3 \neq 3\Delta_1$}

In practical doubly resonant microresonators, fabrication-induced dimensional variations inevitably introduce a residual frequency mismatch between the fundamental resonance and the TH mode, causing the TH detuning $\Delta_3$ to deviate from the ideal triply degenerate relation $\Delta_3 = 3\Delta_1$. Crucially, the fundamental $\mathcal{T}$ invariance of the coupled LLEs [Eq.~(\ref{S1}) and Eq.~\ref{S2}] requires only the simultaneous sign inversion $(\Delta_1, \Delta_3) \to (-\Delta_1, -\Delta_3)$ alongside dispersion reversal, without constraining $\Delta_3$ to equal $3\Delta_1$. Consequently, relaxing the strict degeneracy condition preserves the symmetry protection while unlocking an independent degree of freedom to tailor the TH spectral emission.

\begin{figure*}[htb!]
	\centering
	\includegraphics[width=\linewidth]{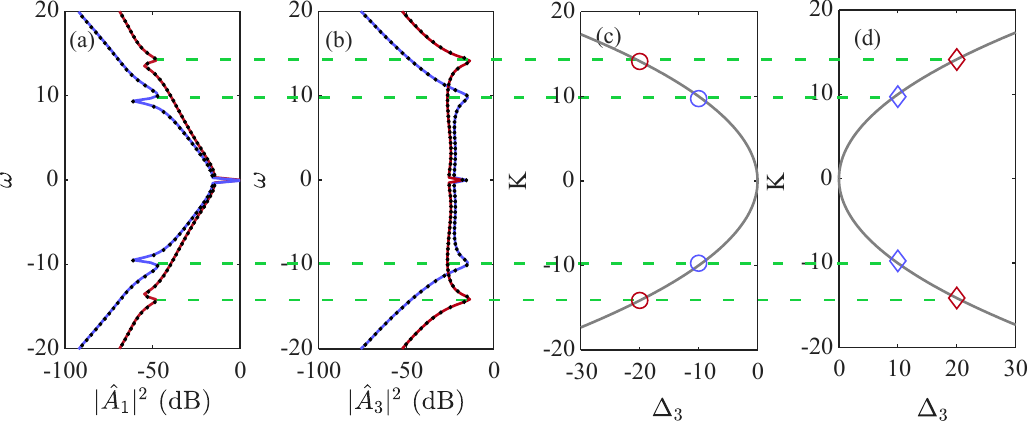}
    \caption{Symmetry-protected spectra and dispersive-wave (DW) tunability under non-degenerate detuning ($\Delta_3 \neq 3\Delta_1$).
    (a) Normalized power spectra $|\hat{A}_1|^2$ (dB scale) of the fundamental-frequency field.
    (b) Normalized power spectra $|\hat{A}_3|^2$ (dB scale) of the third-harmonic (TH) field, featuring paired resonant DW peaks at $K_\pm$.
    (c), (d) Solution-branch diagrams of resonant wavenumber $K$ versus TH detuning $\Delta_3$ in the negative-detuning ($k_1'' = 1, k_3'' = -0.2, \Delta_1 = -5$) and positive-detuning ($k_1'' = -1, k_3'' = 0.2, \Delta_1 = 5$) regimes, respectively. Markers denote the $K_\pm$ pairs extracted from the spectra in panel (b).
    Simulations compare $(\Delta_1, \Delta_3) = (-5, -10)$ (blue solid) and $(-5, -20)$ (red solid) against their conjugate counterparts $(5, 10)$ and $(5, 20)$ (black dotted traces) at $\Delta k' = 0$.}
    \label{figS2}
\end{figure*}

Figure~\ref{figS2} demonstrates this robustness by comparing non-degenerate configurations ($\Delta_3 \neq 3\Delta_1$) across opposite dispersion--detuning landscapes at $\Delta k' = 0$. Specifically, $(\Delta_1, \Delta_3) = (-5, -10)$ and $(-5, -20)$ in the normal-FF-GVD regime ($k_1'' = 1, k_3'' = -0.2$) versus their conjugate counterparts $(5, 10)$ and $(5, 20)$ in the anomalous-FF-GVD regime ($k_1'' = -1, k_3'' = 0.2$). As shown in Figs.~\ref{figS2}(a) and \ref{figS2}(b), the flat-top platicon envelope of the TH field and the localized core of the FF soliton remain intact despite substantial deviations from $\Delta_3 = 3\Delta_1$. Moreover, the spectra of mutually conjugate parameter pairs (solid curves versus black dotted traces) overlap with machine-precision accuracy across the entire bandwidth, confirming that exact $\mathcal{T}$ symmetry persists throughout the non-degenerate parameter space.

Furthermore, varying $\Delta_3$ independently of $\Delta_1$ provides a precise, continuous tuning knob for engineering the spectral bandwidth and sideband frequencies of the TH comb. As governed by the phase-matching condition $K_\pm = \pm\sqrt{2\Delta_3/k_3''}$ [Eq.~(\ref{S23}) with $\Delta k' = 0$], real-valued DW sidebands emerge universally whenever $k_3'' \Delta_3 > 0$. As illustrated in Figs.~\ref{figS2}(c) and \ref{figS2}(d), the numerically extracted DW wavenumbers (markers) follow the analytical parabolic solution branches (gray solid curves) across both detuning quadrants. Increasing $|\Delta_3|$ smoothly shifts the resonant DW peaks outward to larger wavenumbers, expanding the flat-top TH comb span without destabilizing the underlying fundamental soliton. This resilience against detuning mismatch eliminates the need for sub-nanometer resonance alignment in experiments and offers practical design guidelines for broadband visible and ultraviolet microcomb generation.

\section{Experimental Feasibility in Wide-Bandgap Integrated Microresonators}

To assess the experimental viability of symmetry-protected dual-color dissipative solitons, we consider a high-$Q$ wide-bandgap integrated microresonator platform such as stoichiometric silicon nitride ($\mathrm{Si_3N_4}$) or silica ($\mathrm{SiO_2}$), where coherent third-harmonic generation (THG) and short-wavelength/visible emission have been demonstrated in microresonators \cite{wang2016frequency,carmon2007visible}. Unlike narrow-bandgap semiconductors (e.g., AlGaAs), $\mathrm{Si_3N_4}$ (bandgap $\sim 5\,\mathrm{eV}$, transparency window extending down to $\sim 400\,\mathrm{nm}$) avoids interband single-photon absorption at the TH wavelength, supporting low-loss operation across both the fundamental ($\omega_1$, e.g., $1550\,\mathrm{nm}$) and TH ($3\omega_1$, e.g., $517\,\mathrm{nm}$) bands.

As established in Sec.~S1, entering the cascaded effective quintic nonlinearity (EQN) regime requires keeping the dimensionless ratio $\mathcal{R} = \gamma_1/(|\hat{Q}|I_0)$ small ($\mathcal{R} \ll 1$) and safely below the full-model breakdown threshold ($\mathcal{R}_{\text{crit}} \approx 0.076$). In wafer-scale $\mathrm{Si_3N_4}$ microrings, intrinsic quality factors exceeding $Q_1 \sim 10^7$ in the telecom band are well established \cite{liu2021high}, while visible-band quality factors around $Q_3 \sim 10^6\text{--}10^7$ (corresponding to $\alpha = \kappa_3/\kappa_1 = 3Q_1/Q_3 \sim 0.3\text{--}3$, as in high-$Q$ visible/composite microresonator demonstrations \cite{surya2018efficient}) represent a viable target window given low material absorption, provided short-wavelength scattering and bus-to-ring coupling are co-optimized. By operating near $|\Delta_3| \approx \alpha$ and engineering intermodal phase matching between the fundamental $\mathrm{TE_{00}}$ mode and a higher-order visible mode (such as $\mathrm{TE_{20}}$ or $\mathrm{TM_{20}}$) to maximize nonlinear mode overlap, the cascaded fifth-order response can dominate over background cubic self-phase modulation (SPM) while maintaining $\mathcal{R} \lesssim 0.06$. For a representative $\mathrm{Si_3N_4}$ microring ($\mathrm{FSR} \approx 100\,\mathrm{GHz}$, nonlinear parameter $\gamma_{\mathrm{NL}} \approx 1\,\mathrm{W^{-1}m^{-1}}$, and $Q_1 \approx 5 \times 10^6$), operating in this regime corresponds to a continuous-wave (CW) on-chip pump power of $P_{\mathrm{in}} \sim 50\text{--}150\,\mathrm{mW}$, accessible with standard amplified tunable diode lasers.

Furthermore, this symmetry-protected mechanism removes the need for anomalous group-velocity dispersion (GVD) at short wavelengths. Standard $\mathrm{Si_3N_4}$ waveguides naturally exhibit normal GVD ($k''_{1,3} > 0$) across both the $1550\,\mathrm{nm}$ and $517\,\mathrm{nm}$ bands \cite{moss2013new}. By independently tuning the TH resonance detuning $\Delta_3 < 0$ via integrated microheaters (thermo-optic tuning) or dual-bus coupling control during a reversed scan across the blue-detuned side ($\Delta_1 < 0$) of the fundamental resonance, the cavity accesses the symmetry-protected soliton existence domain. Experimentally, this state manifests as synchronized soliton steps in the transmitted pump and generated TH traces, accompanied by a phase-locked visible frequency comb with dispersive-wave sidebands governed by the phase-matching condition in Sec.~S6, providing a clear signature of cascaded EQN-stabilized solitons in the normal-dispersion regime.

\section{Reversed-Scan Excitation Dynamics and Synchronized Soliton Steps}

\begin{figure*}[htb!]
	\centering
	\includegraphics[width=\linewidth]{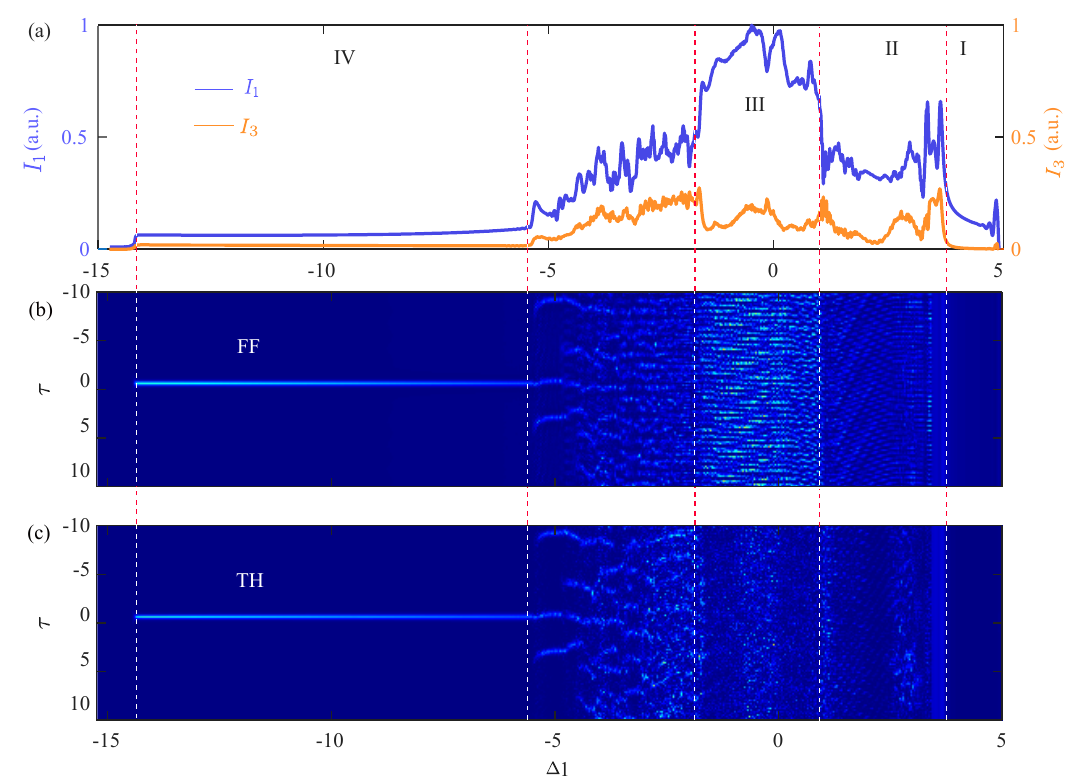}
    \caption{Dynamical excitation of a symmetry-protected dual-color soliton via reversed red-to-blue detuning sweeping ($\Delta_1$ scanned from $+5$ to $-15$ at $\Delta_3 = 3\Delta_1$, $k''_1 = 1$, $k''_3 = 2$, $f = 6$, and $\alpha = 1$). (a) Evolution of the normalized intracavity powers $I_1$ (blue) and $I_3$ (orange) versus $\Delta_1$. Vertical dashed lines demarcate four distinct dynamical regimes: (I) homogeneous CW background, (II) primary Turing patterns, (III) spatiotemporal chaos, and (IV) the synchronized dual-color soliton step ($\Delta_1 \in [-5.5, -14.4]$). (b), (c) Corresponding spatiotemporal intensity evolutions of the FF and TH fields in the fast-time frame $\tau$.}
    \label{figS_sweep}
\end{figure*}

To demonstrate that the symmetry-protected dual-color bright solitons are dynamically accessible from realistic experimental noise without requiring seeded initial pulses, we simulate continuous laser-frequency scanning with initial noise seed across the resonance. Mirroring the conventional blue-to-red tuning protocol used in anomalous-dispersion Kerr cavities, accessing the normal-dispersion ($k''_1 = 1, k''_3 = 2$), blue-detuned regime requires a \textit{reversed} red-to-blue detuning sweep. Figure~\ref{figS_sweep} illustrates the full bifurcation dynamics initialized from weak white noise as the fundamental detuning $\Delta_1$ is swept linearly from $+5$ to $-15$ (with $\Delta_3 = 3\Delta_1$, $f = 6$, and $\alpha = 1$).

As $\Delta_1$ decreases across the resonance, the coupled system traverses four well-defined dynamical regimes demarcated by vertical dashed lines in Fig.~\ref{figS_sweep}. Starting from a featureless CW background in the far red-detuned region ($\mathrm{I}$), the cavity crosses the MI threshold into a periodic Turing-pattern state ($\mathrm{II}$), which subsequently destabilizes into broadband spatiotemporal chaos ($\mathrm{III}$) near zero detuning. Upon entering the deeply blue-detuned regime ($\Delta_1 \lesssim -5.5$, region $\mathrm{IV}$), the chaotic fluctuations spontaneously collapse onto a single, stationary dual-color bright soliton [Figs.~\ref{figS_sweep}(b) and \ref{figS_sweep}(c)]. 

Crucially, this transition manifests in the intracavity power traces [Fig.~\ref{figS_sweep}(a)] as a flat, synchronized "soliton step" spanning $\Delta_1 \in [-5.5, -14.4]$ across both the FF ($I_1$) and TH ($I_3$) bands, before the soliton eventually annihilates back into the lower CW branch once $\Delta_1$ crosses the lower existence boundary at $\Delta_1 \approx -14.4$. The simultaneous onset and termination of the power plateaus in both harmonics confirm strong inter-band phase locking throughout the scan, providing a direct, experimentally observable signature for deterministic soliton generation in the normal-dispersion, blue-detuned regime.

\putbib[SI-Ref] 
\end{bibunit}

\end{document}